\documentclass{article}
\usepackage[T1]{fontenc}
\usepackage{lmodern}
\usepackage{amsmath}
\usepackage{amssymb}
\usepackage{amsthm}
\usepackage{microtype}
\usepackage{tikz}
\usepackage{cite}
\usepackage[hidelinks]{hyperref}
\usetikzlibrary{arrows.meta, positioning}

\newtheorem{definition}{Definition}[section]
\newtheorem{lemma}{Lemma}[section]
\newtheorem{theorem}{Theorem}[section]
\newtheorem{example}{Example}[section]
\newtheorem{remark}{Remark}[section]

\title{Feature Codes from Weight Observations}
\author{Zirui Meng\\[4pt] Tianjin University}
\date{}

\hypersetup{
  pdftitle={Feature Codes from Weight Observations},
  pdfauthor={Zirui Meng},
  pdfkeywords={feature codes, weight-observation channel, sliding-window weight, cyclic codes, concatenated codes}
}

\begin{document}

\maketitle

\begin{abstract}
In many practical communication and storage systems, the receiver, limited by
hardware or power constraints, can obtain only coarse statistics of the
transmitted signal. This paper studies feature codes for such a
weight-observation channel, where a sliding window of length $b$ yields only the
Hamming weight of each window, which is compared with a threshold $s$ to produce
a feature vector. Because this feature map is nonlinear, even a good code may
collapse to zero feature distance, so codes must be designed directly for the
feature distance.

For binary linear codes, we construct transmitted sequences so that the feature
vectors of distinct codewords are far apart, and derive lower bounds. For $b=2$,
the two-feature vector formed by the OR and AND features satisfies
$$
d_{\mathrm{OR}}(\mathbf x,\mathbf y)+d_{\mathrm{AND}}(\mathbf x,\mathbf y)
\ge d_H(\Delta\mathbf x,\Delta\mathbf y),
$$
bounding the nonlinear two-feature distance from below by the Hamming distance
of the codewords after the linear map $\Delta$. By block concatenation and
repetition extension this extends to arbitrary $b$, giving for the constructed
codes the design-distance lower bound
$$
D_{\mathrm{feat}}\ge \bigl[2(L-r)d_0+r d_1\bigr]d_{\mathrm{out}},
$$
where $D_{\mathrm{feat}}$ is the minimum feature distance of the designed code.
This bound separates the parameters and provides guidance for system design.
\end{abstract}


\section{Introduction}

In the classical coding model for communication and storage systems, the receiver obtains the exact value of every symbol. For a binary code, the transmitter sends a sequence $\mathbf{x}\in\mathbb{F}_2^n$; the receiver observes $\hat{\mathbf{x}}\in\mathbb{F}_2^n$ and recovers the message using an error-correcting code. Such a model assumes that the receiver can resolve every symbol exactly.

In many practical systems, precise symbol detection is difficult because of hardware complexity, power constraints, or physical-layer mechanisms, and the receiver may only obtain coarse statistics of the transmitted signal. The weight-observation channel studied in this paper is an abstraction of such scenarios: the receiver slides a window of fixed length $b$ over the sequence, but only learns the Hamming weight of each window, rather than the individual symbols within that window. If the transmitted sequence is $\mathbf{x}=(x_0,\dots,x_{n-1})\in\mathbb{F}_2^n$ and the received sequence is $\hat{\mathbf{x}}$, the receiver computes the weight sequence $\{\hat{w}_i\}_{i=0}^{n-1}$, where
$$
\hat{w}_i=\sum_{j=0}^{b-1} \hat{x}_{(i+j)\bmod n}.
$$
Thus only the weight statistic of each window is preserved, while the positional information inside the window is erased.

To facilitate decoding, the receiver compares each window weight with a threshold $s$, producing the feature bit
$$
\hat z_i=\mathbf{1}_{\{\hat{w}_i\ge s\}}.
$$
The vector $\hat{\mathbf z}=(\hat z_0,\dots,\hat z_{n-1})$ is called the feature vector of the received sequence with window length $b$ and threshold $s$. To recover the message from $\hat{\mathbf z}$, a necessary condition is that the feature vectors of any two distinct codewords are sufficiently far apart. The central problem of this paper is the following: under the constraint that the transmitted sequences form a linear code, design a set of transmitted sequences such that, for given $b$ and threshold configuration, the minimum Hamming distance between the feature vectors of distinct codewords is as large as possible, and derive a lower bound.

Such an observation model applies to settings in which precise symbol observations are unavailable: for example, simplified memory readout requires only local weight counts; molecular communication and DNA storage can rely on local concentration or base-composition statistics; low-power sensor networks use event counts and threshold alarms; and photon-counting receivers detect signals based on energy.

The coding problem under window weight observations is closely related to two classes of coding problems. Symbol-pair codes, introduced by Cassuto and Blaum~\cite{cassuto2011codes}, model a channel in which the receiver reads adjacent symbol pairs through a window of length $2$ and obtains the values of the pair, rather than individual symbols. Symbol-pair codes have been generalized to $b$-symbol read channels, in which the receiver reads a window of $b$ consecutive symbols as a whole~\cite{yaakobi2016constructions, ding2018maximum}. The observation of a symbol-pair code is the symbol pair, whereas our observation is the window weight. Nevertheless, construction techniques from the theory of symbol-pair codes inspire the structural design in this paper~\cite{cassuto2011symbol}. Sliding window weight-constrained (SWC) codes~\cite{immink2020properties} directly constrain the transmitted sequence so that the weight of every window satisfies a prescribed condition, making the sequence naturally compatible with the weight-observation channel; however, most existing constructions~\cite{immink2020block} focus on constraints such as run-length limits and DC-balance, and do not provide explicit lower bounds on the Hamming distance between feature vectors~\cite{nguyen2021efficient}.

The paper proceeds from $b=2$ to general $b$. We first consider the case $b=2$: we give an example showing the limitation of a single feature, then introduce the two-feature structure, and obtain an inequality that reduces the problem to designing codes with good Hamming distance, followed by several constructions that produce longer codes via block concatenation. We then extend the results to arbitrary window length $b$ through a two-level structure, obtaining the unified minimum-distance lower bound
$$
D_{\mathrm{feat}}\ge (2(L-r)d_0+r d_1)\,d_{\mathrm{out}},
$$
where $r=|b-2s+1|$ and $L\ge\max(s,b-s+1)$. This formula separates the parameters of the outer code, the inner code, and the sliding window, and provides explicit guidance for system design and distance computation.

\section{Preliminaries}

For standard background on linear codes and cyclic codes, see~\cite{macwilliams1977theory, lin2001error, lint1999introduction, blahut2003algebraic, ling2004coding}; the classical Hamming, Reed--Solomon, and BCH codes originate in~\cite{hamming1950error, reed1960polynomial, bose1960class, gorenstein1961class}. This section briefly recalls linear codes, defines the weight-observation channel and the feature map, and describes the encoding and decoding flow.

\begin{remark}
Throughout this paper, coordinates of all vectors and sequences are indexed from $0$, so that the indexing is consistent with modular arithmetic.
\end{remark}

Let $q$ be a prime power and let $\mathbb{F}_q$ be the finite field with $q$ elements. A $q$-ary code $C$ of length $n$ is a nonempty subset of $\mathbb{F}_q^n$. The Hamming distance of $C$ is defined by
$$
d_H(C) = \min_{\mathbf{c}\neq\mathbf{c}'\in C} d_H(\mathbf{c}, \mathbf{c}'),
$$
where $d_H(\mathbf{c}, \mathbf{c}')$ is the number of positions in which $\mathbf{c}$ and $\mathbf{c}'$ differ, that is,
$$
d_H(\mathbf{c},\mathbf{c}')=\sum_{i=0}^{n-1} \mathbf{1}_{\{c_i\neq c'_i\}}.
$$
For $\mathbf{x}\in\mathbb{F}_q^n$, let $w_H(\mathbf{x})=d_H(\mathbf{x},\mathbf{0})$ denote its Hamming weight.

If $C$ is a linear subspace of $\mathbb{F}_q^n$, then $C$ is called a linear code. A linear code of length $n$, dimension $k$, and minimum Hamming distance $d$ is called an $[n,k,d]$ code, where $d=d_H(C)$. A linear code can be represented by a generator matrix $G\in\mathbb{F}_q^{k\times n}$ whose rows form a basis, so that
$$
C=\{\mathbf{u}G:\mathbf{u}\in\mathbb{F}_q^k\}.
$$
Equivalently, it can be described by a parity-check matrix $H\in\mathbb{F}_q^{(n-k)\times n}$:
$$
C=\{\mathbf{c}\in\mathbb{F}_q^n: H\mathbf{c}^{\top}=\mathbf{0}\}.
$$

\begin{definition}
For $\mathbf{x}=(x_0,x_1,\dots,x_{n-1})\in\mathbb{F}_2^n$, let the window length $b$ be a positive integer with $1\le b\le n$. For each coordinate $i$, define the weight of the $i$-th window by
$$
w_i:=w_H(x_i,x_{i+1},\dots,x_{i+b-1}),
$$
where the indices are taken modulo $n$. This yields the window weight sequence $\mathbf{w}=(w_0,\dots,w_{n-1})$, with $w_i\in\{0,1,\dots,b\}$.
\end{definition}

\begin{definition}
Given an integer threshold $s$ with $1\le s\le b$, define the feature bit
$$
z_i=\mathbf{1}_{\{w_i\ge s\}}.
$$
The vector $\mathbf{z}=(z_0,\dots,z_{n-1})\in\mathbb{F}_2^n$ is called the feature vector of $\mathbf{x}$ with window length $b$ and threshold $s$.
\end{definition}

These definitions induce the feature map $\Phi_{b,s}:\mathbb{F}_2^n\to\mathbb{F}_2^n$, which first maps a binary vector $\mathbf{x}$ to its window weight sequence $\mathbf{w}$, and then converts it entry-wise into a feature vector:
$$
\Phi_{b,s}(\mathbf{x})=\mathbf{z}.
$$
For $\mathbf{x},\mathbf{x}'\in\mathbb{F}_2^n$, we call $d_H(\Phi_{b,s}(\mathbf{x}),\Phi_{b,s}(\mathbf{x}'))$ their feature distance with window length $b$ and threshold $s$, abbreviated as the $(b,s)$-feature distance.

In the weight-observation channel, the complete communication flow is as follows.
\begin{enumerate}
    \item Encoding: the message is mapped by the coding scheme to a transmitted sequence $\mathbf{x}\in\mathbb{F}_2^n$.
    \item Channel observation: the receiver obtains $\hat{\mathbf{x}}$ and computes the sliding-window weight sequence $\hat{\mathbf{w}}$.
    \item Feature extraction: the receiver applies the feature map $\Phi_{b,s}$ to $\hat{\mathbf{x}}$ and obtains the feature vector $\hat{\mathbf{z}}$.
    \item Decoding: the receiver decodes from the feature vector $\hat{\mathbf{z}}$ and recovers the original message.
\end{enumerate}

\begin{figure}[htbp]
    \centering
    \begin{tikzpicture}[
        node distance=0.7cm,
        box/.style={
            rectangle, draw, rounded corners,
            text width=3.0cm, align=center, font=\small,
            minimum height=0.7cm, inner sep=4pt
        },
        arrow/.style={-{Stealth}, thick}
    ]
        \node[box] (info) {Message $\mathbf u$};
        \node[box, below=of info] (x) {Transmitted sequence $\mathbf{x}$};
        \node[box, below=of x] (xhat) {Received sequence $\hat{\mathbf{x}}$};
        \node[box, below=of xhat] (zhat) {Feature vector $\hat{\mathbf{z}}$};
        \node[box, below=of zhat] (info2) {Message $\mathbf u$};
        \draw[arrow] (info) -- node[right, overlay] {Encoding} (x);
        \draw[arrow] (x) -- node[right, overlay] {Transmission} (xhat);
        \draw[arrow] (xhat) -- node[right, overlay] {Feature extraction} (zhat);
        \draw[arrow] (zhat) -- node[right, overlay] {Decoding} (info2);
    \end{tikzpicture}
    \caption{Encoding and decoding flow of feature codes}
    \label{fig:encoding-decoding-flow}
\end{figure}
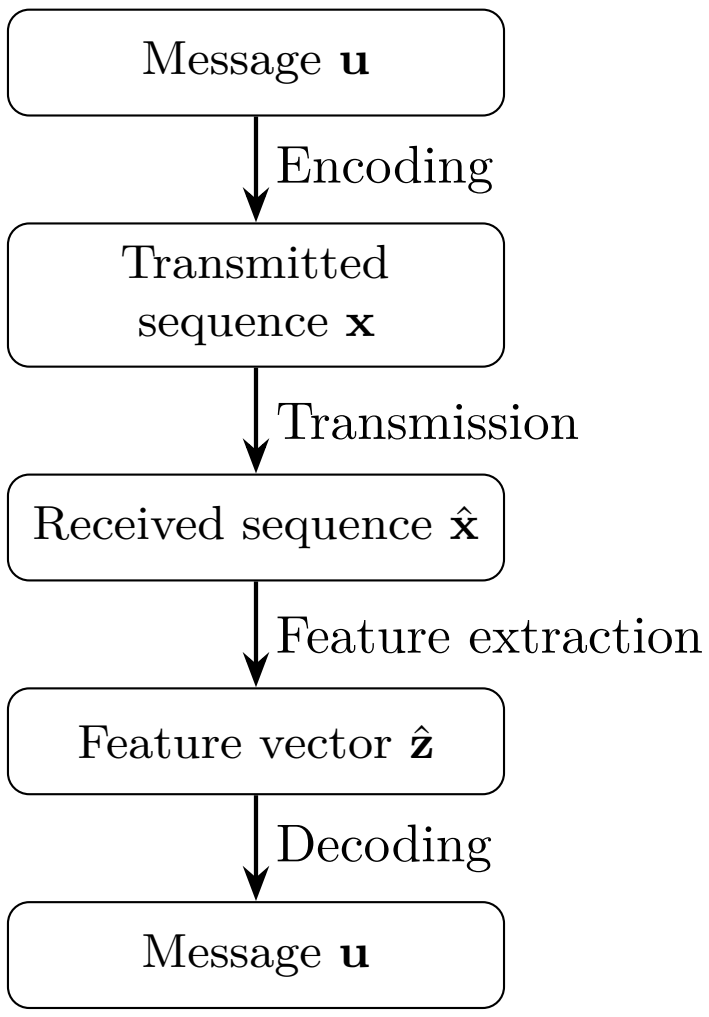

This flow is illustrated in Fig.~\ref{fig:encoding-decoding-flow}.

In this flow, the effectiveness of the coding scheme depends on how well the feature vectors of different transmitted sequences are separated. Since the feature map is nonlinear, even a good code may become indistinguishable after feature extraction. It is therefore necessary to design the transmitted sequences so that their feature vectors remain sufficiently separated.

\section{Two-Feature Concatenation: Distance Lower Bounds and Code Design}

In this section we study a two-feature scheme for window length $b=2$. The two features tell us whether the window is nonempty and whether it is full. This idea originated from our initial exploration, where we found that with a single feature it is not easy to relate the feature distance to the Hamming distance of the code itself, and in some cases the feature distance can even be zero, making it difficult to estimate. Take the Hamming $[7,4,3]$ code as an example. This is a classical good code, with generator matrix
$$
G = \begin{pmatrix}
1 & 0 & 0 & 0 & 1 & 1 & 0 \\
0 & 1 & 0 & 0 & 1 & 0 & 1 \\
0 & 0 & 1 & 0 & 0 & 1 & 1 \\
0 & 0 & 0 & 1 & 1 & 1 & 1
\end{pmatrix}.
$$
Consider its $(2,1)$-feature distance. The code contains the two codewords
$$
\mathbf{c}_1=(1,0,1,0,1,0,1),\qquad
\mathbf{c}_2=(1,1,1,1,1,1,1),
$$
whose feature vectors are the same, so their $(2,1)$-feature distance is $0$. In other words, a receiver that only extracts a single feature cannot distinguish these two codewords.

To overcome the possibility of zero feature distance with a single feature, we introduce the two-feature scheme for $b=2$, where the window weight is $w_i=w_H(x_i,x_{i+1})\in\{0,1,2\}$. For the threshold $s=1$, the feature bit $\mathbf{1}_{\{w_i\ge 1\}}$ equals $1$ whenever at least one of the two bits is nonzero, which is analogous to the logical OR; we call the $(2,1)$-feature the OR feature. For the threshold $s=2$, the feature bit $\mathbf{1}_{\{w_i\ge 2\}}$ equals $1$ only when both bits are $1$, which is analogous to the logical AND; we call the $(2,2)$-feature the AND feature. Concatenating the OR feature vector and the AND feature vector gives a total feature vector of doubled length. The total feature distance between two codewords is then the sum of their OR distance and AND distance.

\begin{definition}\label{def:or-and}
Let $\mathbf{x}\in\mathbb{F}_2^n$ and let $w_i=w_H(x_i,x_{i+1})$. Define the OR feature vector $\mathbf{o}(\mathbf{x})$ and the AND feature vector $\mathbf{a}(\mathbf{x})$ by
$$
o_i(\mathbf{x}) = \mathbf{1}_{\{w_i\ge 1\}}, \quad
a_i(\mathbf{x}) = \mathbf{1}_{\{w_i\ge 2\}}, \qquad i=0,\dots,n-1.
$$
For $\mathbf{x},\mathbf{y}\in\mathbb{F}_2^n$, define their OR distance and AND distance by
$$
d_{\mathrm{OR}}(\mathbf{x},\mathbf{y}) := d_H(\mathbf{o}(\mathbf{x}),\mathbf{o}(\mathbf{y})), \qquad
d_{\mathrm{AND}}(\mathbf{x},\mathbf{y}) := d_H(\mathbf{a}(\mathbf{x}),\mathbf{a}(\mathbf{y})).
$$
Define the two-feature map $\mathbf Z:\mathbb{F}_2^n\to\mathbb{F}_2^{2n}$ by
$$
\mathbf Z(\mathbf{x}) = (o_0,\dots,o_{n-1}, a_0,\dots,a_{n-1}).
$$
Then $\mathbf Z(\mathbf{x})$ is the two-feature vector of $\mathbf{x}$, and by definition,
$$
d_H(\mathbf Z(\mathbf{x}),\mathbf Z(\mathbf{y})) = d_{\mathrm{OR}}(\mathbf{x},\mathbf{y}) + d_{\mathrm{AND}}(\mathbf{x},\mathbf{y}).
$$
\end{definition}

Before stating the theorem, we introduce the cyclic difference map.
\begin{definition}
For $\mathbf{x}\in\mathbb{F}_2^n$, define the cyclic difference map $\Delta:\mathbb{F}_2^n\to\mathbb{F}_2^n$ by
$$
\Delta(\mathbf{x}) = (x_0\oplus x_1, x_1\oplus x_2, \dots, x_{n-1}\oplus x_0),
$$
where $\oplus$ denotes addition in $\mathbb{F}_2$.
\end{definition}

\begin{theorem}\label{thm:or-and-identity}
For any $\mathbf{x},\mathbf{y}\in\mathbb{F}_2^n$,
$$
d_{\mathrm{OR}}(\mathbf{x},\mathbf{y}) + d_{\mathrm{AND}}(\mathbf{x},\mathbf{y}) = d_H(\Delta\mathbf{x},\Delta\mathbf{y}) + 2 N_{00,11}(\mathbf{x},\mathbf{y}),
$$
where $\Delta\mathbf{x}$ denotes the image of $\mathbf{x}$ under the cyclic difference map, and $N_{00,11}(\mathbf{x},\mathbf{y})$ is the number of positions $i$ with $\{(x_i,x_{i+1}),(y_i,y_{i+1})\}=\{(0,0),(1,1)\}$. Since $N_{00,11}\ge 0$, we immediately obtain
$$
d_H(\mathbf{Z}(\mathbf{x}),\mathbf{Z}(\mathbf{y}))\ge d_H(\Delta\mathbf{x},\Delta\mathbf{y}).
$$
\end{theorem}

\begin{proof}
It suffices to prove the identity entry-wise. For each position $i$,
$$
\mathbf{1}_{\{o_i(\mathbf{x})\neq o_i(\mathbf{y})\}} + \mathbf{1}_{\{a_i(\mathbf{x})\neq a_i(\mathbf{y})\}}
=
\mathbf{1}_{\{(\Delta\mathbf{x})_i\neq(\Delta\mathbf{y})_i\}} + 2N_i,
$$
where
$$
N_i = \mathbf{1}_{\{\{(x_i,x_{i+1}),(y_i,y_{i+1})\}=\{(0,0),(1,1)\}\}}
$$
is the contribution of the $i$-th position to $N_{00,11}$. Summing over $i$ yields the identity.

Fix $i$, and set
$$
u=w_H(x_i,x_{i+1}),\qquad v=w_H(y_i,y_{i+1}),
$$
and
$$
p=(o_i(\mathbf{x}),a_i(\mathbf{x})),\qquad q=(o_i(\mathbf{y}),a_i(\mathbf{y})).
$$
By the definitions of the OR and AND features, $p$ is determined by $u$: its first $u$ coordinates are $1$ and the remaining coordinates are $0$; similarly for $q$. Hence the number of coordinates in which $p$ and $q$ differ is exactly $|u-v|$, that is,
$$
\mathbf{1}_{\{o_i(\mathbf{x})\neq o_i(\mathbf{y})\}} + \mathbf{1}_{\{a_i(\mathbf{x})\neq a_i(\mathbf{y})\}}
= d_H(p,q) = |u-v|.
$$
On the other hand, $(\Delta\mathbf{x})_i = x_i\oplus x_{i+1} = u\bmod 2$ and $(\Delta\mathbf{y})_i = v\bmod 2$, so
$$
\mathbf{1}_{\{(\Delta\mathbf{x})_i\neq(\Delta\mathbf{y})_i\}}
= \mathbf{1}_{\{u\not\equiv v\pmod{2}\}}.
$$
Also, $N_i = \mathbf{1}_{\{\{u,v\}=\{0,2\}\}}$. For $u,v\in\{0,1,2\}$, the only case in which $u\neq v$ and $u,v$ have the same parity is $\{u,v\}=\{0,2\}$; hence
$$
\mathbf{1}_{\{u\neq v\}} = \mathbf{1}_{\{u\not\equiv v\pmod{2}\}} + N_i.
$$
When $u\neq v$, $|u-v|$ equals $2$ only in the case $\{u,v\}=\{0,2\}$, and equals $1$ otherwise. Therefore
$$
|u-v| = \mathbf{1}_{\{u\neq v\}} + N_i
= \mathbf{1}_{\{u\not\equiv v\pmod{2}\}} + 2N_i.
$$
This proves the entry-wise identity. Summing over $i=0,\dots,n-1$ yields the identity; the inequality follows from $N_{00,11}\ge 0$ and $d_H(\mathbf Z(\mathbf{x}),\mathbf Z(\mathbf{y})) = d_{\mathrm{OR}} + d_{\mathrm{AND}}$.
\end{proof}

By Theorem~\ref{thm:or-and-identity}, the two-feature distance is bounded below by the difference distance $d_H(\Delta\mathbf{x},\Delta\mathbf{y})$. When $\mathbf{x}$ and $\mathbf{y}$ are taken from the same linear code $C$, both $\Delta\mathbf{x}$ and $\Delta\mathbf{y}$ lie in $\Delta(C)$. If $\Delta$ is injective on $C$, then the minimum distance of $\Delta(C)$ directly gives a lower bound on the difference distance; conversely, if $\Delta$ has a nontrivial kernel on $C$, this lower bound degenerates to $0$. We therefore want codes $C$ on which $\Delta$ is injective and $\Delta(C)$ has large minimum distance. The kernel of $\Delta$ on the whole space $\mathbb{F}_2^n$ is $\{\mathbf{0},\mathbf{1}\}$, so injectivity of $\Delta$ on $C$ is determined entirely by whether the all-one vector $\mathbf{1}$ lies in $C$. It turns out that cyclic codes provide such algebraic constructions~\cite{macwilliams1977theory}.

\begin{theorem}\label{thm:cyclic-delta-image}
Let $C$ be a binary cyclic code of length $n$ with generator polynomial $g(x)$. Write
$$
x^n-1 = (x+1)^\nu h(x), \qquad h(1)\neq 0,
$$
and write
$$
g(x) = (x+1)^r g_0(x), \qquad 0\le r\le \nu,\quad g_0\mid h,\quad g_0(1)\neq 0.
$$
Then:
\begin{enumerate}
    \item If $r<\nu$, then $\mathbf{1}\in C$, $\Delta$ is not injective on $C$, and $\Delta(C)$ is the cyclic code generated by $(x+1)g(x)$, a proper subspace of $C$.
    \item If $r=\nu$, then $\mathbf{1}\notin C$, $\Delta$ is injective on $C$, and $\Delta(C)=C$. In this case, $d_{\min}(\Delta(C)) = d_{\min}(C)$.
\end{enumerate}
\end{theorem}

\begin{proof}
For a codeword $c\in C$, let $c(x)$ be its polynomial representation. In the polynomial ring $\mathbb{F}_2[x]/(x^n-1)$, a direct computation gives
$$
\Delta c(x) = x^{-1}(x+1)c(x) \pmod{x^n-1}.
$$
Since $x^{-1}$ is a unit, the generator polynomial of the cyclic code $\Delta(C)$ is
$$
\begin{aligned}
\gcd\bigl((x+1)g(x),\, x^n-1\bigr)
&= \gcd\bigl((x+1)^{r+1}g_0(x),\, (x+1)^\nu h(x)\bigr) \\
&= (x+1)^{\min(r+1,\nu)} g_0(x).
\end{aligned}
$$
The all-one vector $\mathbf{1}$ corresponds to the polynomial
$$
1+x+\cdots+x^{n-1} = \frac{x^n-1}{x+1} = (x+1)^{\nu-1} h(x).
$$
We distinguish two cases. Case 1: $r<\nu$. Then the generator polynomial of $\Delta(C)$ is $(x+1)g$, so $\Delta(C)$ is a proper subspace of $C$ of dimension one less. Since $g\mid (x+1)^{\nu-1}h$, we have $\mathbf{1}\in C$, and the kernel of $\Delta$ on $C$ is $\{\mathbf{0},\mathbf{1}\}$.
Case 2: $r=\nu$. Then the generator polynomial of $\Delta(C)$ is $g$, so $\Delta(C)=C$. The vector $\mathbf{1}$ corresponds to $(x+1)^{\nu-1}h$, whose power of $x+1$ is smaller than that in $g$; hence $\mathbf{1}\notin C$, and $\Delta$ is injective on $C$. Together with $\Delta(C)=C$, this shows that $\Delta$ is a bijection from $C$ to itself, and therefore $d_{\min}(\Delta(C))=d_{\min}(C)$.
\end{proof}

\begin{example}\label{ex:cyclic-delta-7}
Let $n=7$. Over $\mathbb F_2$ we have
$$
x^7-1=(x+1)(x^3+x+1)(x^3+x^2+1),
$$
and hence $\nu=1$ in the notation of Theorem~\ref{thm:cyclic-delta-image}.
\begin{enumerate}
    \item Take the cyclic Hamming code $C=[7,4,3]$ with generator polynomial
    $g(x)=x^3+x+1$. Here $r=0<\nu=1$, so Theorem~\ref{thm:cyclic-delta-image}
    gives $\mathbf{1}\in C$, $\Delta$ is not injective on $C$, and $\Delta(C)$ is
    the cyclic code generated by $(x+1)g(x)=x^4+x^3+x^2+1$, that is, the
    even-weight subcode $[7,3,4]$, a proper subspace of $C$.
    \item Take the even-weight subcode $C=[7,3,4]$ itself, with generator
    polynomial $g(x)=(x+1)(x^3+x+1)$. Here $r=\nu=1$, so
    Theorem~\ref{thm:cyclic-delta-image} gives $\mathbf{1}\notin C$, $\Delta$ is
    injective on $C$, and $\Delta(C)=C$; consequently
    $d_{\min}(\Delta(C))=d_{\min}(C)=4$.
\end{enumerate}
This contrast shows why the construction requires the generator polynomial to
contain the full power of $x+1$ dividing $x^n-1$: the Hamming code has good
Hamming distance but contains $\mathbf{1}$, so $\Delta$ is not injective on it;
multiplying by $x+1$ yields the even-weight subcode, on which $\Delta$ is
injective and $\Delta(C)=C$.
\end{example}

We now show how to build longer codes by concatenation. As a first step, we define the block-wise cyclic difference.
\begin{definition}\label{def:block-delta}
For a block $\mathbf a=(a_0,\dots,a_{t-1})\in\mathbb F_2^t$ of length $t$, regarded as a part of a longer sequence, define its block-wise cyclic difference by
$$
\Delta(\mathbf a)=(a_0\oplus a_1,\ a_1\oplus a_2,\ \dots,\ a_{t-1}\oplus a_0),
$$
where the block $\mathbf a$ is closed cyclically on itself: the last coordinate $a_{t-1}$ wraps around to the first coordinate $a_0$ of the block, rather than to the next symbol of the sequence, so the cyclic difference stays inside this part. When $\Delta$ is applied to an entire sequence, it is understood in the sense defined earlier; the two definitions agree in that case.
\end{definition}

For a block $(0,u_1,\dots,u_{t-1})$ whose first coordinate is fixed to $0$, the block-wise cyclic difference is
$$
\Delta(0,u_1,\dots,u_{t-1})=(0\oplus u_1,\ u_1\oplus u_2,\ \dots,\ u_{t-2}\oplus u_{t-1},\ u_{t-1}\oplus 0).
$$
The last coordinate comes from $u_{t-1}\oplus 0$. In other words, the first coordinate of the next block, which would appear at the block boundary, is replaced by the fixed zero; hence the cyclic difference creates no new coupling across block boundaries. This is precisely the idea of controlling adjacent coupling by fixed separators in symbol-pair codes.

For example, take two blocks $\mathbf a=(0,a_1,a_2)$ and $\mathbf b=(0,b_1,b_2)$. As individual blocks,
$$
\Delta(\mathbf a)=(0\oplus a_1,\ a_1\oplus a_2,\ a_2\oplus 0),
$$
$$
\Delta(\mathbf b)=(0\oplus b_1,\ b_1\oplus b_2,\ b_2\oplus 0).
$$
Concatenate the two blocks as $\mathbf x=(\mathbf a,\mathbf b)$. Then
$$
\Delta(\mathbf x)
=(0\oplus a_1,\ a_1\oplus a_2,\ a_2\oplus 0,\ 0\oplus b_1,\ b_1\oplus b_2,\ b_2\oplus 0)
=(\Delta(\mathbf a),\Delta(\mathbf b)).
$$
Comparing this with the all-zero sequence $\mathbf 0$ of the same length gives
$$
d_H(\Delta(\mathbf x),\mathbf 0)
=d_H(\Delta(\mathbf a),\mathbf 0)+d_H(\Delta(\mathbf b),\mathbf 0),
$$
which is exactly the sum of the difference distances of the individual blocks. Since both $\Delta$ and block concatenation are linear, for general $\mathbf x=(\mathbf a,\mathbf b)$ and $\mathbf y=(\mathbf c,\mathbf d)$ with all blocks having first coordinate zero, applying this observation to $\mathbf x\oplus\mathbf y$ gives
$$
d_H(\Delta(\mathbf x),\Delta(\mathbf y))
=d_H(\Delta(\mathbf a),\Delta(\mathbf c))+d_H(\Delta(\mathbf b),\Delta(\mathbf d)).
$$
The same argument extends to any number of blocks, so longer composite codes can be built from shorter block codes.

\begin{definition}\label{def:concat}
Let $C\subseteq\mathbb F_q^m$ be a $q$-ary outer code with minimum distance $d_C$. Take a binary block code
$$
D\subseteq\{0\}\times\mathbb F_2^{t-1}
$$
with $|D|\ge q$, and an injection $\psi:\mathbb F_q\to D$. For each outer codeword $\mathbf c=(c_0,\dots,c_{m-1})$, define the concatenated sequence
$$
\mathbf x=(\psi(c_0),\dots,\psi(c_{m-1})).
$$
Define
$$
d_{\Delta}=\min_{a\ne b} d_H(\Delta(\psi(a)),\Delta(\psi(b))).
$$
We call this construction the concatenation construction.
\end{definition}

For two outer codewords $\mathbf c,\mathbf c'\in C$, let $\mathbf x,\mathbf y$ be the corresponding concatenated sequences. By the block decomposition of Definition~\ref{def:block-delta},
$$
d_H(\Delta\mathbf x,\Delta\mathbf y)
=\sum_{j=0}^{m-1} d_H\bigl(\Delta(\psi(c_j)),\Delta(\psi(c'_j))\bigr).
$$
If $c_j\ne c'_j$, the corresponding term is at least $d_{\Delta}$; if $c_j=c'_j$, it is $0$. Hence
$$
d_H(\Delta\mathbf x,\Delta\mathbf y)\ge d_{\Delta}\, d_H(\mathbf c,\mathbf c')\ge d_{\Delta}\, d_C.
$$
By Theorem~\ref{thm:or-and-identity},
$$
d_H(\mathbf Z(\mathbf x),\mathbf Z(\mathbf y))
\ge d_H(\Delta\mathbf x,\Delta\mathbf y)
\ge d_{\Delta}\, d_H(\mathbf c,\mathbf c')\ge d_{\Delta}\, d_C.
$$
Thus, for $b=2$, the two-feature distance of the concatenated code is controlled by $d_{\Delta}$ and the outer distance $d_C$. The task of inner code design is therefore to maximize $d_{\Delta}$.

Set the inner block length to $t$ and let $L=t-1$. According to Definition~\ref{def:concat}, we need a binary linear code $D\subseteq\{0\}\times\mathbb F_2^{t-1}$ whose first coordinate is zero. By Theorem~\ref{thm:cyclic-delta-image}, if $C_0\subseteq\mathbb F_2^L$ is a cyclic code whose generator polynomial contains the full power of $x+1$ dividing $x^L-1$, then $\Delta(C_0)=C_0$ and $\Delta$ is injective on $C_0$. Prepending a fixed zero to every codeword of $C_0$ yields a code $D$. For every nonzero $u\in C_0$, we have $w_H(\Delta(0,u))\ge w_H(\Delta(u))$ because $u_0+u_{L-1}\ge u_0\oplus u_{L-1}$, and since $\Delta(C_0)=C_0$ this gives
$$
d_{\Delta}\ge d_{\min}(C_0).
$$
However, the value of $L=t-1$ does not restrict the choice of the code length: we first take a good cyclic code and then shorten it to length $L$.

\begin{example}\label{ex:bch-shortened}
We describe the shortened even-weight BCH subcode construction.
\begin{enumerate}
    \item Take a binary primitive BCH code $C_{\mathrm{BCH}}$ of length $T=2^\ell-1$ and designed distance $\delta$, with generator polynomial $g_{\mathrm{BCH}}(x)$. Set
    $$
    g(x)=(x+1)g_{\mathrm{BCH}}(x);
    $$
    if $x+1\mid g_{\mathrm{BCH}}$, take $g=g_{\mathrm{BCH}}$ directly. This gives the even-weight subcode $C$ of $C_{\mathrm{BCH}}$ of length $T$. By Theorem~\ref{thm:cyclic-delta-image}, $\Delta(C)=C$ and $\Delta$ is injective on $C$; hence $d_{\min}(\Delta(C))=d_{\min}(C)\ge\delta$.
    \item Let $L=t-1\le T$. Shorten $C$ by taking the codewords whose last $T-L$ coordinates are zero and deleting those coordinates. This gives a shortened code $C_0$ of length $L$. Shortening does not decrease the minimum distance, so $d_{\min}(C_0)\ge d_{\min}(C)\ge\delta$.
    \item Prepend a fixed zero to every codeword of $C_0$ to obtain the block code
    $$
    D=\{0\}\times C_0.
    $$
    By Definition~\ref{def:concat}, an injection $\psi:\mathbb F_q\to D$ must exist, so the parameters should satisfy $|D|\ge q$.
\end{enumerate}
\end{example}

To bound $d_{\Delta}$ for the shortened code, restore for each $u\in C_0$ the deleted zero coordinates to obtain $\tilde u\in C$. If $L<T$, the deleted coordinates are zero, so $w_H(\Delta(0,u))=w_H(\Delta(\tilde u))$; if $L=T$, then $\tilde u=u$ and $w_H(\Delta(0,u))\ge w_H(\Delta(\tilde u))$ by the inequality $u_0+u_{L-1}\ge u_0\oplus u_{L-1}$ shown above. Since $\Delta$ is injective on $C$, $\Delta(\tilde u)$ is a nonzero codeword of $C$, hence its weight is at least $d_{\min}(C)\ge\delta$. Therefore $w_H(\Delta(0,u))\ge\delta$ for every nonzero $u\in C_0$, and since $D=\{0\}\times C_0$ is linear,
$$
d_{\Delta}\ge\delta.
$$

For example, take $t=16$, so that $L=15$. Using the even-weight subcode of the $[15,7,5]$ BCH code gives parameters $[15,6,6]$. Here $L=T$, so no shortening is needed, and $d_{\Delta}=6$. The outer code must satisfy $q\le 2^6=64$; one can take a Reed--Solomon code $C_{\mathrm{out}}=[63,k,64-k]$ over $\mathbb F_{64}$ with minimum distance $d_{\mathrm{out}}=64-k$. By the block decomposition of Definition~\ref{def:concat} and Theorem~\ref{thm:or-and-identity}, the two-feature distance between any two distinct outer codewords is at least
$$
d_{\Delta}\,d_{\mathrm{out}}=6\,(64-k).
$$
Hence we obtain a two-feature code of length $n=63\cdot 16=1008$ whose two-feature distance is at least $6(64-k)$.

\section{A General Construction for Arbitrary Window Length}

The previous section solved the distance lower bounds and the inner code design for $b=2$. In this section we extend the results to arbitrary window length $b$: we first discuss the simplest direct repetition construction, and then introduce a first-level block code and prove a unified minimum-distance lower bound.

\begin{definition}\label{def:direct-repeat}
Define the repetition map $\rho_L:\mathbb F_2\to\mathbb F_2^L$ by
$$
\rho_L(0)=0^L,\qquad \rho_L(1)=1^L,
$$
where $0^L$ and $1^L$ denote the all-zero and all-one vectors of length $L$, respectively. For $\mathbf x=(x_0,\dots,x_{n-1})\in\mathbb F_2^n$, its repetition extension is
$$
\rho_L(\mathbf x)=(\rho_L(x_0),\dots,\rho_L(x_{n-1}))\in\mathbb F_2^{nL}.
$$
Given a window length $b$ and symmetric thresholds $s,s^*=b+1-s$, extend the two-feature map to
$$
\mathbf Z(\mathbf x)=(\Phi_{b,s}(\mathbf x),\Phi_{b,s^*}(\mathbf x)).
$$
Throughout, assume that $L\ge\max(s,s^*)$. We call this construction the direct repetition construction.
\end{definition}

We first give an exact distance identity, which decomposes the two-feature distance after repetition extension into a linear combination of a single-bit part and an adjacent-bit OR/AND part.

\begin{lemma}\label{lem:rep-distance}
Let $\mathbf x,\mathbf y\in\mathbb F_2^n$. In the notation above, if $L\ge\max(s,s^*)$, then
$$
d_H(\mathbf Z(\rho_L(\mathbf x)),\mathbf Z(\rho_L(\mathbf y)))
=2(L-r)\,d_H(\mathbf x,\mathbf y)
+r\bigl(d_{\mathrm{OR}}(\mathbf x,\mathbf y)+d_{\mathrm{AND}}(\mathbf x,\mathbf y)\bigr),
$$
where $r=|b-2s+1|$, and $d_{\mathrm{OR}},d_{\mathrm{AND}}$ are the OR and AND distances defined in Definition~\ref{def:or-and}.
\end{lemma}

\begin{proof}
Interchanging the two thresholds only swaps the two halves of the concatenated vector and does not change the Hamming distance, so we may assume $s\le s^*$. Then $r=b-2s+1$, and $L\ge s^*=b+1-s$ implies
$$
b+1-L\le s\le s^*\le L.
$$
All indices below are taken modulo $n$. Set
$$
g(u,v)=\bigl(\mathbf 1_{\{u+v\ge 1\}},\,\mathbf 1_{\{u+v\ge 2\}}\bigr),
$$
where $u+v$ is ordinary integer addition, so that $g(u,v)$ is the pair consisting of the logical OR and logical AND of $u$ and $v$. Let $A=d_{\mathrm{OR}}(\mathbf x,\mathbf y)+d_{\mathrm{AND}}(\mathbf x,\mathbf y)$. For each window, define its contribution to be the number of the two feature bits on which the two sequences differ. Let $F_j$ be the total contribution of the $L$ windows starting in the $j$-th block, and sum over $j$.

\emph{Case 1: $L\ge b-1$.} Then a window crosses at most two blocks. There are $L-b+1$ windows completely contained in a block, zero when $L=b-1$; inside such a block the bits are all $0$ or all $1$, so both feature bits equal the block bit, and the contribution is $2(L-b+1)\mathbf 1_{x_j\ne y_j}$. The windows crossing two adjacent blocks correspond to parameters $p=1,\dots,b-1$, each appearing once, with window weight $p x_j+(b-p)x_{j+1}$. Comparing $p$ with the thresholds gives:
\begin{itemize}
    \item if $p<s$: the feature pair depends only on $x_{j+1}$, contribution $2\mathbf 1_{x_{j+1}\ne y_{j+1}}$;
    \item if $s\le p\le b-s$: the feature pair is exactly $g(x_j,x_{j+1})$, contribution $d_H(g(x_j,x_{j+1}),g(y_j,y_{j+1}))$;
    \item if $p>b-s$: the feature pair depends only on $x_j$, contribution $2\mathbf 1_{x_j\ne y_j}$.
\end{itemize}
The first and third classes each contain $s-1$ values of $p$, and the middle class contains $r$ values. Hence
$$
\begin{aligned}
F_j ={}& 2(L-b+1)\mathbf 1_{x_j\ne y_j}
+ 2(s-1)\bigl(\mathbf 1_{x_j\ne y_j}+\mathbf 1_{x_{j+1}\ne y_{j+1}}\bigr) \\
&+ r\, d_H\bigl(g(x_j,x_{j+1}),g(y_j,y_{j+1})\bigr).
\end{aligned}
$$
Summing over $j$ and using $\sum_j(\mathbf 1_{x_j\ne y_j}+\mathbf 1_{x_{j+1}\ne y_{j+1}})=2 d_H(\mathbf x,\mathbf y)$, we obtain
$$
\begin{aligned}
d_H(\mathbf Z(\rho_L(\mathbf x)),\mathbf Z(\rho_L(\mathbf y)))
&= 2(L-b+1)d_H(\mathbf x,\mathbf y) + 4(s-1)d_H(\mathbf x,\mathbf y) + rA \\
&= 2(L-r)d_H(\mathbf x,\mathbf y) + rA,
\end{aligned}
$$
where the last step uses $4(s-1)=2(b-1-r)$.

\emph{Case 2: $L<b-1$.} Now no window is completely contained in a block. The windows starting in the $j$-th block have parameters $p=L-a$ for $a=0,\dots,L-1$, and split into two classes:
\begin{itemize}
    \item If $p\le b-L-1$, the window crosses three blocks and has weight $p x_j + L x_{j+1} + (b-p-L)x_{j+2}$. Since $L\ge s^*$ and $s\ge b+1-L$: if $x_{j+1}=1$, the weight is at least $L\ge s^*$, so both feature bits are $1$; if $x_{j+1}=0$, the weight is at most $p+(b-p-L)=b-L\le s-1$, so both feature bits are $0$. Thus both feature bits equal $x_{j+1}$, and the contribution is $2\mathbf 1_{x_{j+1}\ne y_{j+1}}$. There are $b-L-1$ such values of $p$.
    \item If $b-L\le p\le L$, the window crosses two blocks and has weight $p x_j+(b-p)x_{j+1}$. By the same comparison as in Case 1, the contribution of these windows is
    $$
    (s+L-b)\cdot 2\mathbf 1_{x_{j+1}\ne y_{j+1}} + r\cdot d_H(g(x_j,x_{j+1}),g(y_j,y_{j+1})) + (s+L-b)\cdot 2\mathbf 1_{x_j\ne y_j}.
    $$
\end{itemize}
Set $c=s+L-b$. Then
$$
\begin{aligned}
F_j ={}& 2(b-L-1)\mathbf 1_{x_{j+1}\ne y_{j+1}} + 2c\,\mathbf 1_{x_{j+1}\ne y_{j+1}} \\
&+ r\, d_H\bigl(g(x_j,x_{j+1}),g(y_j,y_{j+1})\bigr) + 2c\,\mathbf 1_{x_j\ne y_j}.
\end{aligned}
$$
Summing over $j$ gives
$$
d_H(\mathbf Z(\rho_L(\mathbf x)),\mathbf Z(\rho_L(\mathbf y))) = \bigl[2(b-L-1)+4c\bigr] d_H(\mathbf x,\mathbf y) + rA.
$$
Substituting $c=s+L-b$, we have
$$
2(b-L-1)+4(s+L-b) = 2L - 2(b-2s+1) = 2(L-r),
$$
so again $d_H(\mathbf Z(\rho_L(\mathbf x)),\mathbf Z(\rho_L(\mathbf y)))=2(L-r)d_H(\mathbf x,\mathbf y)+rA$.
\end{proof}

Now consider the direct repetition construction. Let $C\subseteq\mathbb F_2^m$ be a binary cyclic code with minimum distance $d_C$, chosen as in Theorem~\ref{thm:cyclic-delta-image} so that $\Delta(C)=C$ and $\Delta$ is injective on $C$. For any two distinct codewords $\mathbf c,\mathbf c'\in C$,
$$
d_H(\Delta\mathbf c,\Delta\mathbf c')\ge d_{\min}(\Delta(C))=d_{\min}(C)=d_C.
$$
By Theorem~\ref{thm:or-and-identity},
$$
d_{\mathrm{OR}}(\mathbf c,\mathbf c')+d_{\mathrm{AND}}(\mathbf c,\mathbf c')\ge d_H(\Delta\mathbf c,\Delta\mathbf c')\ge d_C.
$$
By Lemma~\ref{lem:rep-distance},
$$
\begin{aligned}
d_H(\mathbf Z(\rho_L(\mathbf c)),\mathbf Z(\rho_L(\mathbf c')))
&=2(L-r)d_H(\mathbf c,\mathbf c')+r\bigl(d_{\mathrm{OR}}(\mathbf c,\mathbf c')+d_{\mathrm{AND}}(\mathbf c,\mathbf c')\bigr) \\
&\ge 2(L-r)d_C+r d_C=(2L-r)d_C.
\end{aligned}
$$
Therefore the feature distance of the direct repetition construction satisfies
$$
D_{\mathrm{feat}}\ge(2L-r)d_C.
$$
Here we only used the fact that $\Delta$ does not decrease the distance. Constructions for which the difference image has larger distance than the original code do exist: for instance, the $[5,2,3]$ linear code with generator matrix
$$
G=\begin{pmatrix}1&1&0&1&0\\0&1&1&0&1\end{pmatrix}
$$
has minimum distance $3$, while after prepending a fixed zero the minimum distance of its difference image is $4$. The direct repetition construction does not exploit this gain. We now introduce a first-level block code to exploit it.

In the direct repetition construction, the first level does not design the bits before repetition, so the contribution of windows crossing block boundaries is determined only by the difference distance of the original code. To improve the lower bound, we insert a first-level block code $D\subseteq\{0\}\times\mathbb F_2^{t-1}$ with first coordinate zero, map every symbol of a $q$-ary outer code $C_{\mathrm{out}}\subseteq\mathbb F_q^m$ into $D$, and then repeat each bit $L$ times.

\begin{definition}\label{def:two-level-code}
Let $C_{\mathrm{out}}\subseteq\mathbb F_q^m$ be an outer code with minimum distance $d_{\mathrm{out}}$. Take a first-level block code $D\subseteq\{0\}\times\mathbb F_2^{t-1}$ and an injection $\psi:\mathbb F_q\to D$. For $a,b\in\mathbb F_q$, $a\neq b$, define
$$
d_0=\min_{a\neq b} d_H(\psi(a),\psi(b)),\qquad
d_1=\min_{a\neq b} d_H(\Delta(\psi(a)),\Delta(\psi(b))),
$$
where $d_1$ is the quantity $d_{\Delta}$ of Definition~\ref{def:concat}. For each outer codeword $\mathbf c=(c_0,\dots,c_{m-1})$, the first level expands it to
$$
\mathbf x^{(1)}=(\psi(c_0),\dots,\psi(c_{m-1}))\in\mathbb F_2^{mt}.
$$
The second level applies the repetition map of Definition~\ref{def:direct-repeat} to each bit $L$ times, giving the transmitted sequence
$$
\mathbf x=\rho_L(\mathbf x^{(1)})\in\mathbb F_2^{mtL}.
$$
The receiver extracts the two-feature concatenated vector with symmetric thresholds $s,s^*=b+1-s$ as $\mathbf Z(\mathbf x)=(\Phi_{b,s}(\mathbf x),\Phi_{b,s^*}(\mathbf x))$, where $L\ge\max(s,s^*)$. We call this construction the two-level construction.
\end{definition}

\begin{theorem}\label{thm:two-level-code}
In the construction of Definition~\ref{def:two-level-code}, for any two distinct outer codewords $\mathbf c,\mathbf c'\in C_{\mathrm{out}}$, let $\mathbf x^{(1)},\mathbf y^{(1)}$ be the corresponding first-level sequences and let $\mathbf x,\mathbf y$ be the final transmitted sequences. Then
$$
d_H(\mathbf Z(\mathbf x),\mathbf Z(\mathbf y))
\ge [2(L-r)d_0+r d_1]\,d_H(\mathbf c,\mathbf c'),
$$
where $r=|b-2s+1|$. In particular, the minimum feature distance satisfies
$$
D_{\mathrm{feat}}\ge [2(L-r)d_0+r d_1]\,d_{\mathrm{out}}.
$$
\end{theorem}

\begin{proof}
Fix two distinct outer codewords $\mathbf c,\mathbf c'$ and set $\delta=d_H(\mathbf c,\mathbf c')\ge d_{\mathrm{out}}$. By Lemma~\ref{lem:rep-distance},
$$
d_H(\mathbf Z(\mathbf x),\mathbf Z(\mathbf y))
=2(L-r)\,d_H(\mathbf x^{(1)},\mathbf y^{(1)})
+r\bigl(d_{\mathrm{OR}}(\mathbf x^{(1)},\mathbf y^{(1)})+d_{\mathrm{AND}}(\mathbf x^{(1)},\mathbf y^{(1)})\bigr).
$$
By Theorem~\ref{thm:or-and-identity},
$$
d_{\mathrm{OR}}(\mathbf x^{(1)},\mathbf y^{(1)})+d_{\mathrm{AND}}(\mathbf x^{(1)},\mathbf y^{(1)})
\ge d_H(\Delta\mathbf x^{(1)},\Delta\mathbf y^{(1)}).
$$
By the block decomposition of Definition~\ref{def:block-delta}, as in the derivation following Definition~\ref{def:concat},
$$
d_H(\mathbf x^{(1)},\mathbf y^{(1)})\ge d_0\delta,\qquad
d_H(\Delta\mathbf x^{(1)},\Delta\mathbf y^{(1)})\ge d_1\delta.
$$
Substituting these bounds gives
$$
d_H(\mathbf Z(\mathbf x),\mathbf Z(\mathbf y))
\ge 2(L-r)d_0\delta+r d_1\delta
=[2(L-r)d_0+r d_1]\delta
\ge [2(L-r)d_0+r d_1]d_{\mathrm{out}}.
$$
Since this holds for any two distinct outer codewords, the global minimum-distance lower bound follows.
\end{proof}

\begin{figure}[htbp]
    \centering
    \begin{tikzpicture}[
        cell/.style={draw, minimum height=0.7cm, inner sep=2pt, font=\footnotesize,
                     text height=1.5ex, text depth=0.5ex, outer sep=0pt},
        arrow/.style={-{Stealth}, thick}
    ]
        \node[cell, minimum width=1.1cm] at (0.55, 0) {$\alpha^4$};
        \node[cell, minimum width=1.1cm] at (1.65, 0) {$\alpha^2$};
        \node[cell, minimum width=1.1cm] at (2.75, 0) {$\alpha^0$};
        \node[cell, minimum width=2.2cm] at (4.40, 0) {$\alpha^2$};
        \node[cell, minimum width=1.1cm] at (6.05, 0) {$\alpha^3$};
        \node[cell, minimum width=1.1cm] at (7.15, 0) {$\alpha^3$};
        \node[cell, minimum width=1.1cm] at (8.25, 0) {$\alpha^0$};

        \node[cell, minimum width=1.1cm] at (0.55, -1.5) {$\cdots$};
        \node[cell, minimum width=1.1cm] at (1.65, -1.5) {$\cdots$};
        \node[cell, minimum width=1.1cm] at (2.75, -1.5) {$\cdots$};
        \node[cell, minimum width=2.2cm] at (4.40, -1.5) {$01110010$};
        \node[cell, minimum width=1.1cm] at (6.05, -1.5) {$\cdots$};
        \node[cell, minimum width=1.1cm] at (7.15, -1.5) {$\cdots$};
        \node[cell, minimum width=1.1cm] at (8.25, -1.5) {$\cdots$};

        \draw[arrow] (4.40, -0.35) -- node[right, overlay] {$\psi$} (4.40, -1.15);
        \draw[arrow] (4.40, -1.85) -- node[right, overlay] {$\rho_3$} (4.40, -2.65);

        \node[minimum width=6.2cm, minimum height=0.7cm, inner sep=0pt,
              text height=1.5ex, text depth=0.5ex] at (4.40, -3)
              {\scriptsize $000\,111\,111\,111\,000\,000\,111\,000$};
        \draw (1.3, -2.65) rectangle (7.5, -3.35);
        \node[minimum width=1.3cm, minimum height=0.7cm, inner sep=0pt,
              text height=1.5ex, text depth=0.5ex] at (0.65, -3) {$\cdots$};
        \draw (0, -2.65) -- (1.3, -2.65);
        \draw (0, -3.35) -- (1.3, -3.35);
        \node[minimum width=1.3cm, minimum height=0.7cm, inner sep=0pt,
              text height=1.5ex, text depth=0.5ex] at (8.15, -3) {$\cdots$};
        \draw (7.5, -2.65) -- (8.8, -2.65);
        \draw (7.5, -3.35) -- (8.8, -3.35);
    \end{tikzpicture}
    \caption{Two-level construction for $b=3$.}
    \label{fig:two-level-b3}
\end{figure}
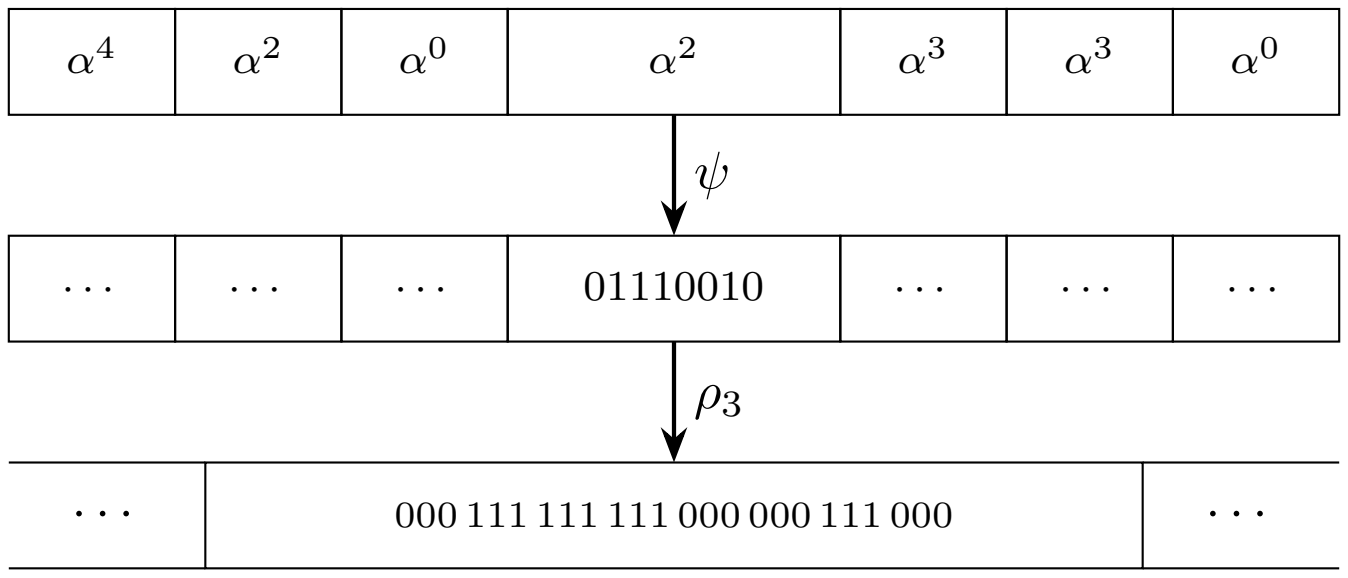

\begin{example}\label{ex:two-level-b3}
Take the even-weight subcode $C_0=[7,3,4]$ of Example~\ref{ex:cyclic-delta-7},
and set $D=\{0\}\times C_0$, so that $t=8$ and $|D|=8$. By
Example~\ref{ex:cyclic-delta-7} we have $d_{\min}(C_0)=4$, hence $d_0=4$; after
prepending a zero, $w_H(\Delta(0,u))\ge w_H(\Delta(u))$ for every nonzero
$u\in C_0$, and a direct computation gives $d_1=4$. Take $q=8$ and a bijection
$\psi:\mathbb F_8\to D$, and as the outer code take the Reed--Solomon code
$C_{\mathrm{out}}=[7,3,5]$ over $\mathbb F_8$ with $d_{\mathrm{out}}=5$.

Take window length $b=3$ and symmetric thresholds $s=1$, $s^*=3$, so that
$r=|b-2s+1|=2$. Choose $L=3\ge\max(s,s^*)=3$. By
Theorem~\ref{thm:two-level-code}, each outer symbol contributes at least
$$
2(L-r)d_0+r d_1=2\cdot 1\cdot 4+2\cdot 4=8+8=16,
$$
so the minimum two-feature distance satisfies
$$
D_{\mathrm{feat}}\ge 16\,d_{\mathrm{out}}=16\cdot 5=80.
$$
The transmitted sequence has length $n=7\cdot 8\cdot 3=168$. This construction is illustrated in Fig.~\ref{fig:two-level-b3} for the outer codeword $(\alpha^4,\alpha^2,\alpha^0,\alpha^2,\alpha^3,\alpha^3,\alpha^0)$, where $\alpha$ is a generator of $\mathbb F_8$.
\end{example}

\section{Conclusion}

This paper studied the design of feature codes for the weight-observation channel. In this channel, the receiver can only obtain the Hamming weight of each sliding window and then obtains a feature vector by thresholding; the positional information of the symbols inside a window is unavailable. Since the feature map is nonlinear, even a code with good Hamming distance may collapse after feature extraction and have zero feature distance. It is therefore necessary to design the transmitted code directly for the feature distance.

Our main results provide computable lower bounds on the feature distance of binary linear codes under weight observations. For window length $b=2$, we introduced the two-feature vector formed by the OR and AND features and proved that
$$
d_{\mathrm{OR}}(\mathbf x,\mathbf y)+d_{\mathrm{AND}}(\mathbf x,\mathbf y)
\ge d_H(\Delta\mathbf x,\Delta\mathbf y),
$$
thereby connecting the two-feature distance with the cyclic difference distance; based on this, we gave inner-code constructions via cyclic codes and block concatenation with a fixed leading zero. For general window length $b$, we used repetition extension and symmetric thresholds to reduce the problem to the case $b=2$, and finally proved the unified minimum-distance lower bound
$$
D_{\mathrm{feat}}\ge [2(L-r)d_0+r d_1]\,d_{\mathrm{out}}.
$$
This bound separates the parameters of the outer code, the inner code, and the sliding window. In particular, increasing the outer-code distance, the inner-code distance, or the cyclic difference distance directly improves the resulting feature distance.

The main contribution of this paper is not a single concrete code, but a construction framework based on block concatenation and repetition extension that leads to the unified lower bound, providing explicit guidance for choosing the window length and threshold. The present construction is restricted to binary codes and symmetric thresholds, and the inner-code parameters may still be improved; future work may study more general threshold configurations, non-binary codes, and the verification and application of the construction in practical storage or communication systems.

\bibliographystyle{IEEEtran}
\bibliography{references}

\end{document}